# Reliability of universal machine-learning interatomic potentials for lattice thermal conductivity calculations

*Zeyu Wang*[1], *Masato Ohnishi*[2,3], *Masatoshi Hanai*[4], *Wei Nong*[5], *Martin Hoffmann Petersen*[5,6], *Toyotaro Suzumura*[4], *Kedar Hippalgaonkar*[5,6], *Junichiro Shiomi*[1,2,3,7]*

1 Department of Mechanical Engineering, The University of Tokyo, Tokyo 113-8654, Japan

2 Institute of Engineering Innovation, The University of Tokyo, Tokyo 113-0032, Japan

3 The Institute of Statistical Mathematics, Research Organization of Information and Systems, Tachikawa, Tokyo 190-8562, Japan

4 Information Technology Center, The University of Tokyo, Tokyo 113-0032, Japan

5 School of Materials Science and Engineering, Nanyang Technological University, Singapore 639798

6 Berkeley Education Alliance for Research in Singapore, CREATE Tower, Singapore 138602

7 RIKEN Center for Advanced Intelligence Project, Tokyo 103-0027, Japan

*E-mail: shiomi@photon.t.u-tokyo.ac.jp

## Abstract

We develop auto-kappa-MLIP, an automated workflow that integrates universal machine-learning interatomic potentials (uMLIPs) into anharmonic lattice dynamics calculations, enabling efficient and systematic lattice thermal conductivity ($\kappa_L$) calculations for diverse crystalline materials. Taking DFT with the Perdew–Burke–Ernzerhof (PBE) functional as the reference, we compute the phonon transport properties of 293 materials with two representative uMLIPs, NequIP-OAM-XL and MACE-MPA-0. The $\kappa_L$ calculated with NequIP-OAM-XL shows no systematic bias relative to DFT with PBE functional, with 94% of the materials within 50% error and a mean absolute symmetric relative error (SRME) of 0.17, but only half of the materials are within 10% error, whereas MACE-MPA-0 gives a larger SRME of 0.37. Accurate calculation of $\kappa_L$ with uMLIPs therefore remains a challenge. A shell-by-shell comparison of the NequIP-OAM-XL force constants shows that the nearest-neighbour second-order (IFC2) and third-order (IFC3) interatomic force constants are both reproduced within about 4.5%. With increasing interaction distance, however, the IFC3 error grows much faster than the IFC2 error. A mode-resolved analysis on strongly anharmonic materials BiLaPd, AuCs and PbTe shows that NequIP-OAM-XL reproduces the phonon dispersions and the scattering phase space well, and that the $\kappa_L$ error originates from the scattering strength. Replacing only the IFC3 while keeping the IFC2 from DFT calculation changes $\kappa_L$ of these three materials by 14–20%. Our results provide quantitative guidance for the use of uMLIPs in thermal transport studies and indicate that future training should constrain both the harmonic dispersion and the third-order force constants.

# 1. Introduction

The lattice thermal conductivity ($\kappa_L$) of crystalline materials is a critical design parameter in a wide variety of technical applications[1–4]. For example, thermoelectric materials require low $\kappa_L$ to enhance ZT[5,6], while the thermal management of power electronics demands high $\kappa_L$ to alleviate heat-dissipation bottlenecks[2,7]. Designing materials for a target $\kappa_L$ property therefore requires high-throughput $\kappa_L$ evaluation across diverse material systems.

Leveraging high-throughput first-principles calculations enables the accelerated discovery of this class of materials. For instance, Carrete et al.[8] studied $\kappa_L$ of 75 half-Heusler compounds with high-throughput calculations, and Petretto et al.[9] constructed a phonon-property database covering 1,521 semiconductor compounds. Recently, Ohnishi et al.[10] developed a first-principles $\kappa_L$ database (Phonix) that contains phonon transport properties for more than 6500 compounds. However, first-principles $\kappa_L$ calculations remain expensive, so these databases are still much smaller than the formation-energy or band-gap datasets routinely used in property regression. Machine learning (ML) surrogate models trained on these data have therefore been used to predict $\kappa_L$ directly from crystal structures. Xie et al.[11] proposed the Crystal Graph Convolutional Neural Network (CGCNN) for predicting properties of inorganic crystals, which captures structural features through graph representations and improves prediction accuracy. Building on this paradigm, Lee et al.[12] combined CGCNN with transfer learning to make predictions from small datasets, Wang et al.[13] extended this method to efficient $\kappa_L$ prediction for crystalline materials, and Wang et al.[14] benchmarked 16 surrogate models on the Phonix data. While such direct-regression approaches are appealingly end-to-end, their performance is fundamentally constrained by the scarcity of $\kappa_L$ reference data from first-principles calculations.

To expand current databases and effectively screen the millions of candidate structures emerging from generative models or ML-accelerated structure searches[15,16], it requires $\kappa_L$ calculations that are both fast and accurate. As $\kappa_L$ is limited by phonon–phonon scattering, which originates from the anharmonicity of the potential energy surface (PES), its calculation requires an accurate description of the interatomic force constants (IFCs)[17]. Theoretically, phonon thermal transport is mainly evaluated via lattice dynamics coupled with the phonon Boltzmann transport equation (BTE)[18–20], molecular dynamics (MD) simulations[21], or atomistic Green’s function methods[22]. The lattice-dynamics approach with DFT-derived IFCs achieves quantitative agreement with experiment for many materials[18–20]. However, extracting the IFCs requires density functional theory (DFT) calculations of the interatomic forces in many supercell configurations with displaced atoms, typically tens to hundreds of configurations per material, which makes such workflows prohibitive for structurally complex or large-unit-cell systems and infeasible for screening across large material spaces.

Machine learning interatomic potentials (MLIPs), such as Moment Tensor Potentials (MTP)[23], Neural Network Potentials (NNP)[24] and Gaussian Approximation Potentials (GAP)[25], can replace these DFT force calculations. Unlike direct regression, MLIPs learn the mapping from local atomic environments to energies and forces, so each DFT supercell calculation supplies many training samples, which enables atomistic simulations at scales previously inaccessible to first-principles methods[26,27]. Nevertheless, MLIPs trained on specific material systems are often difficult to generalize to other systems, limiting their utility for broad materials screening[28,29]. This has motivated the development of universal MLIPs (uMLIPs) trained on broad chemical spaces. A universal material graph with three-body interactions neural network (M3GNet) was trained on over 187,000 crystal structures and demonstrated a pathway for ML-accelerated simulations by modeling the PES of crystals and molecules[30]. Subsequent uMLIPs such as eSEN[31] and MACE[32] have further improved generalization through richer structural descriptors and more expressive neural network architectures. Compared with conventional first-principles calculations, uMLIPs can rapidly predict the energies and interatomic forces of crystal structures at a substantially lower computational cost while maintaining high predictive accuracy, which are therefore a good fit for the $\kappa_L$ calculation framework described above and are already used on a large scale. Li et al.[33] computed $\kappa_L$ of 236,574 dynamically stable crystals with MatterSim and built the $\kappa_L$ database MatterK, although the model has a symmetric relative error of 0.36 with respect to DFT and experimental data and DFT validation was performed for only about 20 candidate materials.

However, growing evidence indicates that uMLIPs tend to produce softened PES or phonon spectra relative to DFT, in turn affecting the accuracy of predicted properties such as surface energies, defect energies and phonon properties. For instance, Deng et al.[34] compared MLIPs and DFT in predicting PES and phonon spectra and identified a systematic softening in MLIP predictions, attributed primarily to biases in the pre-training datasets, which are dominated by ionic relaxation trajectories near local energy minima of the DFT-calculated PES. Loew et al.[35] further examined the applicability of different MLIP architectures for predicting phonon properties of semiconductors and reported substantial performance variations across complex crystal structures. These studies have focused largely on harmonic properties, which are determined by the second derivatives of the PES. Existing benchmarks of uMLIPs for thermal conductivity, such as the mode-resolved $\kappa_{SRME}$ metric of Matbench Discovery, are based on about one hundred materials[36,37] and do not directly compare the IFCs, so the $\kappa_L$ errors cannot reveal whether a good result comes from accurate IFCs or from cancelling errors. Anam et al.[38] used six uMLIPs to calculate the atomic forces in randomly displaced supercells of 2,429 OQMD structures and extracted IFC2 and IFC3. They compared these IFCs extracted from forces calculated by DFT in the same supercells and found that the IFC3 errors are considerably larger than the IFC2 errors. However, all uMLIPs calculations were performed on the DFT-relaxed structures, and the error in IFCs of uMLIPs from DFT included those arising from the difference between the uMLIP-optimized and DFT-optimized structures, i.e. the error in uMLIPs may be overestimated.

To address this gap, we extended auto-kappa, an automated first-principles workflow for anharmonic phonon properties developed for the Phonix database[10], to uMLIPs. This auto-kappa-MLIP workflow integrates uMLIPs into anharmonic lattice dynamics calculations, and we used it to systematically evaluate uMLIPs (NequIP-OAM-XL and MACE-MPA-0) against DFT. In this workflow, each structure is first relaxed with the uMLIP itself, so that the IFCs are calculated at the uMLIP equilibrium structure, as in a case when uMLIPs replace DFT in high-throughput screening. Here we extend the benchmark to a larger set of materials and trace the errors back to the individual IFCs. Our benchmark consists of 293 materials selected from the Phonix database with the Kennard–Stone algorithm[39], spanning six crystal systems with DFT $\kappa_L$ from 0.11 to 1670 $W\ m^{-1}\ K^{-1}$. For the 255 materials which NequIP-OAM-XL yields $\kappa_L$, it shows no systematic bias relative to DFT, but only 51% of the materials are within 10% error, and the errors are larger for low-$\kappa_L$ materials and much larger for materials close to dynamical instability. The $\kappa_L$ errors of MACE-MPA-0 are about twice as large as NequIP-OAM-XL, and its errors in both the harmonic and anharmonic IFCs are also larger. Focusing on NequIP-OAM-XL, whose harmonic properties agree closely with DFT, we compare the second-order IFCs (IFC2) and third-order IFCs (IFC3) cluster by cluster and analyzing representative materials mode by mode, we trace how the errors propagate from the IFCs to the phonon scattering rates and finally to $\kappa_L$. We find that the IFC3 error alone changes $\kappa_L$ of the strongly anharmonic materials BiLaPd, AuCs and PbTe by 14–20%, which is of the same order as the effect of the IFC2 (6–30%), while their scattering phase space differs by less than 8% between the two methods. These errors are significantly larger than typical uncertainties of experimental $\kappa_L$ measurements[40,41], showing that accurate $\kappa_L$ calculation with uMLIPs remains a challenge. These results provide quantitative guidance for the use of uMLIPs in thermal-transport studies and indicate that future training sets and training objectives should explicitly target the IFC3.

# 2. Results

## 2.1 Thermal Conductivity comparison between DFT and uMLIPs

Different exchange–correlation functionals yield different results for material properties in first-principles calculations[42,43]. In particular, phonon properties computed with Perdew–Burke–Ernzerhof (PBE) and PBE revised for solids (PBEsol) differ considerably because of the different equilibrium lattice constants[44,45]. Since the original datasets of Phonix database[10] was computed with the PBEsol functional, we selected about 300 materials from Phonix using Kennard–Stone algorithm[39] and recalculated them using DFT with the PBE functional as the reference. DFT yields $\kappa_L$ for 296 materials, three of which are excluded because their results are not converged and unreliable. For the remaining 293 materials, we calculated $\kappa_L$ by two representative uMLIPs (NequIP-OAM-XL and MACE-MPA-0-medium) with the same auto-kappa workflow and calculation settings as for DFT. Additionally, the non-analytical correction (NAC) is not applied, because the uMLIPs do not provide Born effective charges. Although all 293 materials are dynamically stable in DFT, NequIP-OAM-XL fails to calculate a valid $\kappa_L$ for 38 of them with imaginary frequency. MACE-MPA-0 fails for 54 materials, 41 of which still show imaginary frequencies in a larger supercell and 13 of which change their symmetry during structural relaxation.

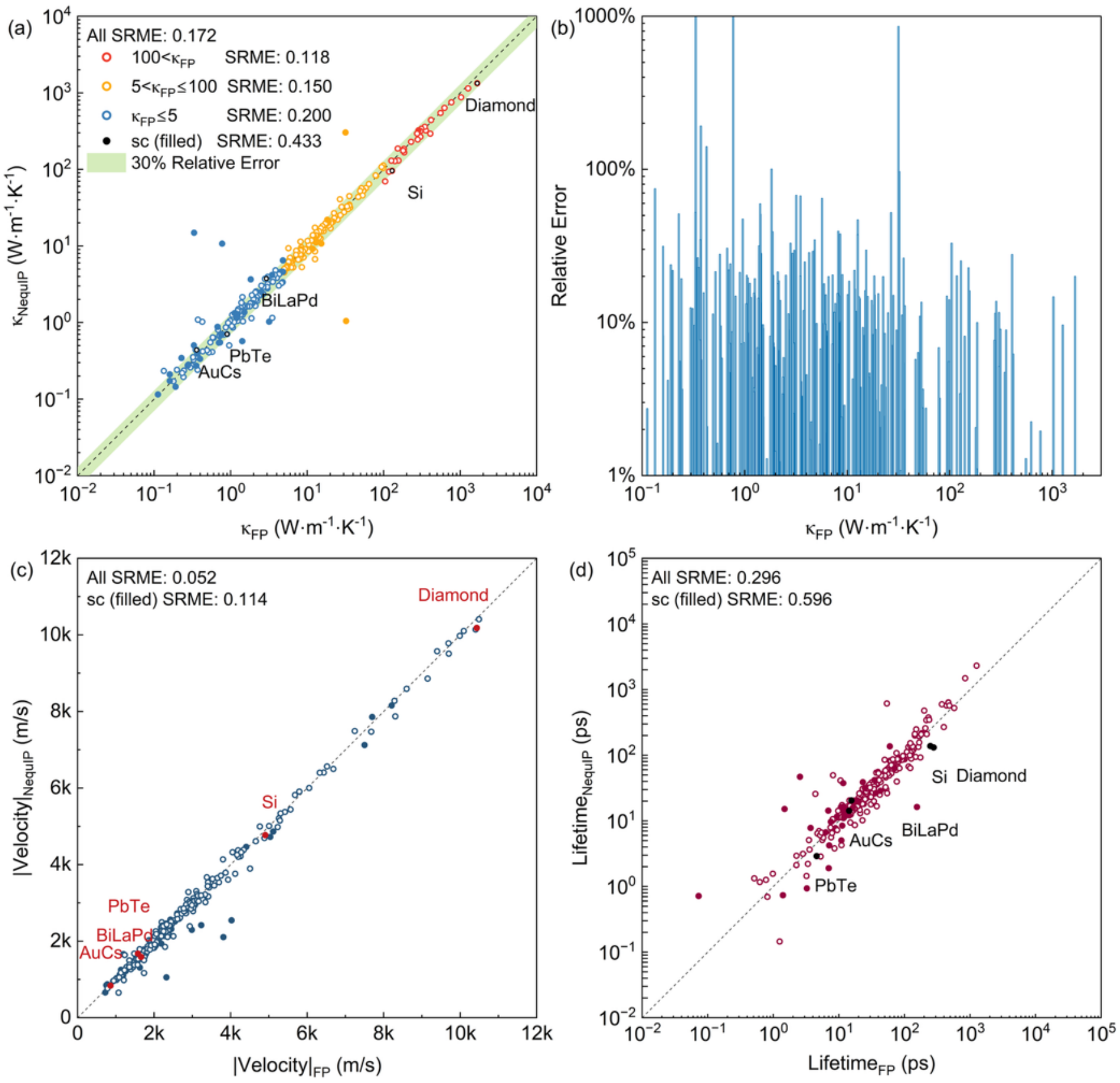

Figure 1. Comparison between NequIP-OAM-XL and DFT with PBE functional for the 255 materials for which both methods yield $\kappa_L$. (a) Lattice thermal conductivity is colored by the DFT $\kappa_L$ ($\kappa_{FP}$) range; the shaded green band marks a relative error of 30%. (b) Relative error $|\kappa_{NequIP} - \kappa_{FP}| / \kappa_{FP}$ of each material versus its $\kappa_{FP}$, plotted on logarithmic axes. Two materials exceed the axis range, with relative errors of 1290% and 4379%. (c) Phonon group velocity and (d) phonon lifetime, both averaged with the modal contribution to $\kappa_{FP}$ as weight (Eq. 2). Filled symbols denote materials for which the IFC2 were computed in a larger supercell by at least one method. The labelled materials are analyzed in Section 2.3.

Figs. 1 and 2 compare the $\kappa_L$ of the two models with DFT results. For the 255 materials, NequIP-OAM-XL shows no systematic bias relative to DFT which is shown in Fig. 1a, with a relative deviation is within 50% for 93.7% and within 100% for 97.6% of the materials. We quantify the deviation of each material by the symmetric relative error (SRE),

$$SRE = \frac{2(\kappa_{uMLIP} - \kappa_{FP})}{(\kappa_{uMLIP} + \kappa_{FP})} \tag{1}$$

The mean absolute SRE (SRME) for NequIP-OAM-XL over the 255 materials is 0.172. The errors of MACE-MPA-0 are clearly larger. For the 239 materials for which it calculated $\kappa_L$, the relative deviation is within 50% for only 76.6% of the materials (within 100% for 93.7%) and the SRME is 0.370.

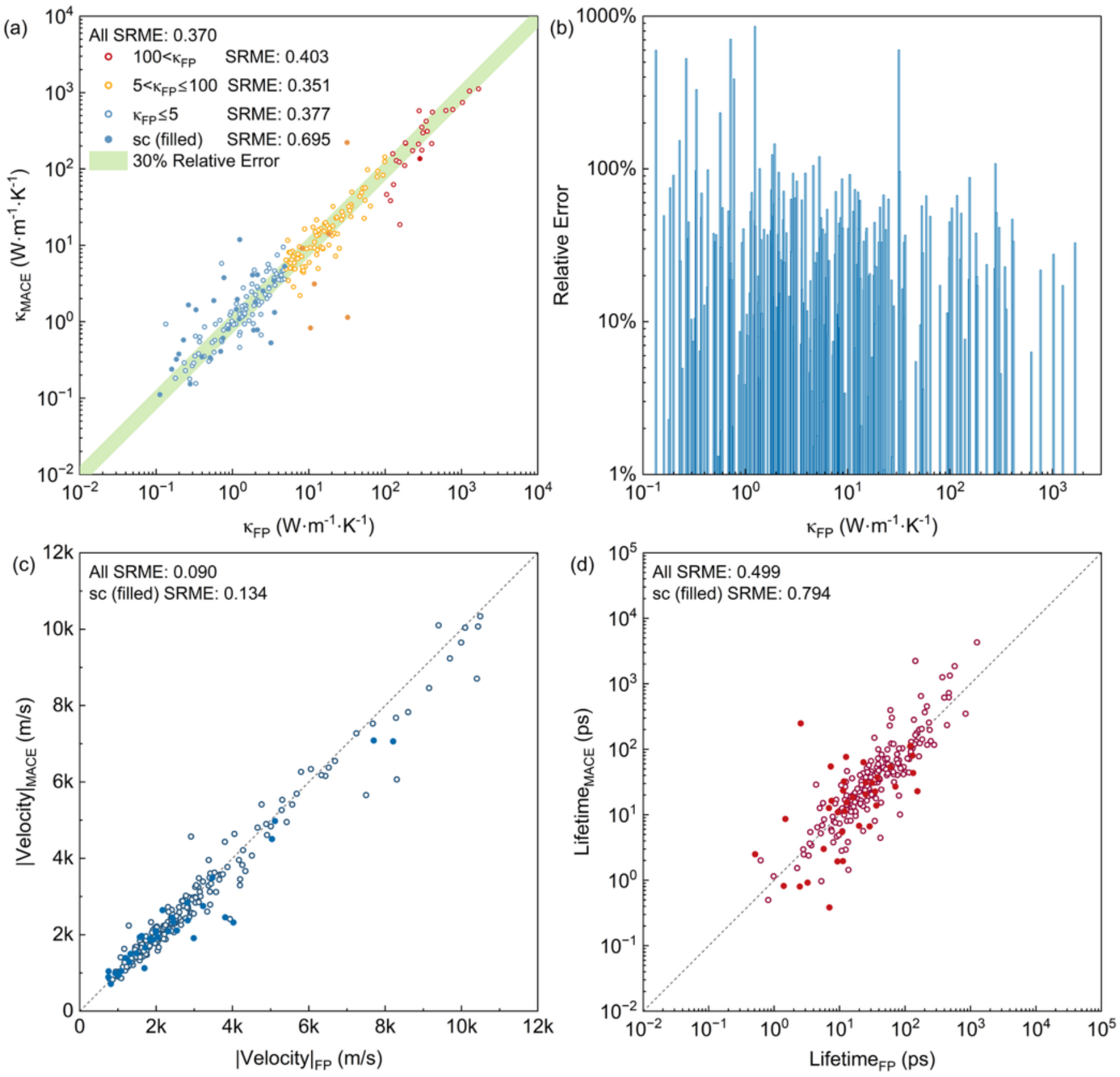

Figure 2. Comparison between MACE-MPA-0 and DFT with PBE functional for the 239 materials for which both methods yield $\kappa_L$. (a) Lattice thermal conductivity is colored by the DFT $\kappa_L$ ($\kappa_{FP}$) range; the shaded green band marks a relative error of 30%. (b) Relative error $|\kappa_{MACE} - \kappa_{FP}| / \kappa_{FP}$ of each material versus its $\kappa_{FP}$, plotted on logarithmic axes. (c) Phonon group velocity and (d) phonon lifetime, both averaged with the modal contribution to $\kappa_{FP}$ as weight (Eq. 2). Filled symbols denote materials for which the IFC2 were computed in a larger supercell by at least one method.

The dependence of the error on $\kappa_L$ also differs between the two models (Figs. 1a and 2a). For NequIP-OAM-XL, the distribution of the relative error depends on $\kappa_L$, and large errors occur mainly in materials with low-$\kappa_L$. When the materials are divided by their DFT $\kappa_L$ into three groups, the SRME is larger for low-$\kappa_L$ materials (Fig. 1a), as the error value is 0.200 for $\kappa_L \leq 5\ \mathrm{W \cdot m^{-1} \cdot K^{-1}}$, 0.150 for $5 < \kappa_L \leq 100\ \mathrm{W \cdot m^{-1} \cdot K^{-1}}$, and 0.118 above $100\ \mathrm{W \cdot m^{-1} \cdot K^{-1}}$. The fraction of materials with a relative error for separate group above 50% is 9.3%, 4.0%, and 0% respectively. For MACE-MPA-0, the SRME in these three ranges is 0.377, 0.351 and 0.403, respectively, and shows a typical underestimation on high-$\kappa_L$, which is consistent with the reported softening of the potential-energy surface in uMLIPs[34].

To identify the origin of the deviations, we compare the phonon group velocities and lifetimes averaged with the modal contribution to $\kappa_L$ as weight,

$$\langle v \rangle = \frac{\sum_\lambda v_\lambda \kappa_\lambda}{\sum_\lambda \kappa_\lambda}, \quad \langle \tau \rangle = \frac{\sum_\lambda \tau_\lambda \kappa_\lambda}{\sum_\lambda \kappa_\lambda} \tag{2}$$

where $\kappa_\lambda = C_\lambda v_\lambda^2 \tau_\lambda$ is the contribution of phonon mode $\lambda$ to $\kappa_L$. The group velocities agree almost perfectly, as the SRME for NequIP-OAM-XL is only 0.052 (Fig. 1c), whereas the lifetimes deviate substantially with SRME 0.296 (Fig. 1d). For MACE-MPA-0, the SRMEs of the group velocity and lifetime are 0.090 and 0.499, both larger than those of NequIP-OAM-XL, but for both models the lifetime error is more than five times the group-velocity error. Therefore, the $\kappa_L$ errors of both uMLIPs originate mainly from the phonon scattering rates rather than from the harmonic dispersion, which we analyse in terms of the anharmonic force constants below.

Among the materials with large deviations, a distinct group consists of those for which at least one of the two methods finds imaginary modes in the initial supercell, so that the IFC2 are recomputed in a larger supercell (filled symbols in Fig. 1 and 2). For NequIP-OAM-XL, the SRME of such materials is 0.433, compared with 0.133 for the other 222 materials. These materials typically have low-$\kappa_L$ and strong anharmonicity. Their geometric mean $\kappa_L$ is $1.50\ \mathrm{W \cdot m^{-1} \cdot K^{-1}}$, compared with $6.75\ \mathrm{W \cdot m^{-1} \cdot K^{-1}}$ for the other materials. Their phonon lifetimes are also much shorter (geometric mean 10.8 versus 30.1 ps), whereas their mean group velocities are similar (the value is 2690 versus 3010 m/s), indicating stronger phonon scattering. This phenomenon is also observed in the MACE-MPA-0.

Anam et al.[38] instead evaluated the uMLIP forces in displaced supercells generated from the DFT-optimized structures. To examine how this affects the evaluation, we performed the calculations for 14 selected materials with the NequIP-OAM-XL forces computed on the DFT supercells and displacement patterns (Section S.3). Because the DFT-optimized structure is not necessarily an equilibrium structure of the uMLIP[34], the uMLIP may predict nonzero residual forces on atoms whose equilibrium positions are not fully determined by crystal symmetry[35] (e.g., wurtzite CdS). When these residual forces on the undisplaced DFT supercell are subtracted, the SRME of these materials is 0.18, compared with 0.50 in the full workflow. However, this lower SRME does not reflect a higher intrinsic accuracy of the uMLIP, because using the DFT-optimized structure bypasses the error caused by the difference between the uMLIP and DFT equilibrium structures, such as deviations in lattice parameters and atomic positions, which also affects the choice of the supercell and the IFC3 cutoff length. Without the subtraction, the residual forces of 16–246 meV/Å in the seven materials with free internal coordinates are absorbed into the IFC3, and $\kappa_L$ becomes 1.5 to 100 times lower than DFT values. Evaluation on the DFT structure therefore does not represent the error in practical use, where the uMLIP is supposed to relax the structure itself.

## 2.2 Error Propagation from Force Constants to Lattice Thermal Conductivity

Since the group velocities of NequIP-OAM-XL are agreeable to those DFT with PBE functional results, its $\kappa_L$ error mainly reflects the errors in the anharmonic force constants, and the following analysis therefore focuses on NequIP-OAM-XL. For MACE-MPA-0, the larger group-velocity error indicates that its $\kappa_L$ error contains both harmonic and anharmonic contributions. To understand the origin of the $\kappa_L$ errors, we compare the IFC2 and IFC3 values of NequIP-OAM-XL and DFT cluster by cluster. Clusters are paired by atom identity and relative displacement vector, and only clusters present on both sides are compared. IFC2 clusters are grouped into neighbour shells by the pair distance and IFC3 clusters by their three interatomic distances, numbered from near to far within each material. In Fig. 3, the error for each neighbour shell is evaluated as the relative Frobenius norm error $\| \Phi_{\mathrm{NequIP}} - \Phi_{\mathrm{FP}} \| / \| \Phi_{\mathrm{FP}} \|$, for each material and then averaging over the entire materials.

The nearest-neighbour IFC2 and IFC3 are both well reproduced, with nearly identical mean errors of 4.40% and 4.51% respectively. With increasing distance, the errors for both IFC2 and IFC3 increase, although that of IFC3 grows much faster. In the second shell the mean errors are 6.59% for IFC2 and 11.31% for IFC3, while in shells 3–5 they reach 9.99% for IFC2 but 24.44% for IFC3. Across the dataset, these shells correspond to interatomic distances (5th–95th percentiles) of 1.2–3.4 Å for shell 1, 1.6–4.5 Å for shell 2, and 1.8–6.7 Å (IFC2) and 1.8–5.4 Å (IFC3) for shells 3–5. Since these distances fall largely within the 6-Å cutoff radius of NequIP-OAM-XL, the corresponding interactions are in principle learnable by the model. Although the pretrained uMLIP already describes short-range harmonic and anharmonic interactions accurately, its main deficiency lies in the IFC3 beyond the nearest-neighbour shell, where the error grows rapidly with interaction distance.

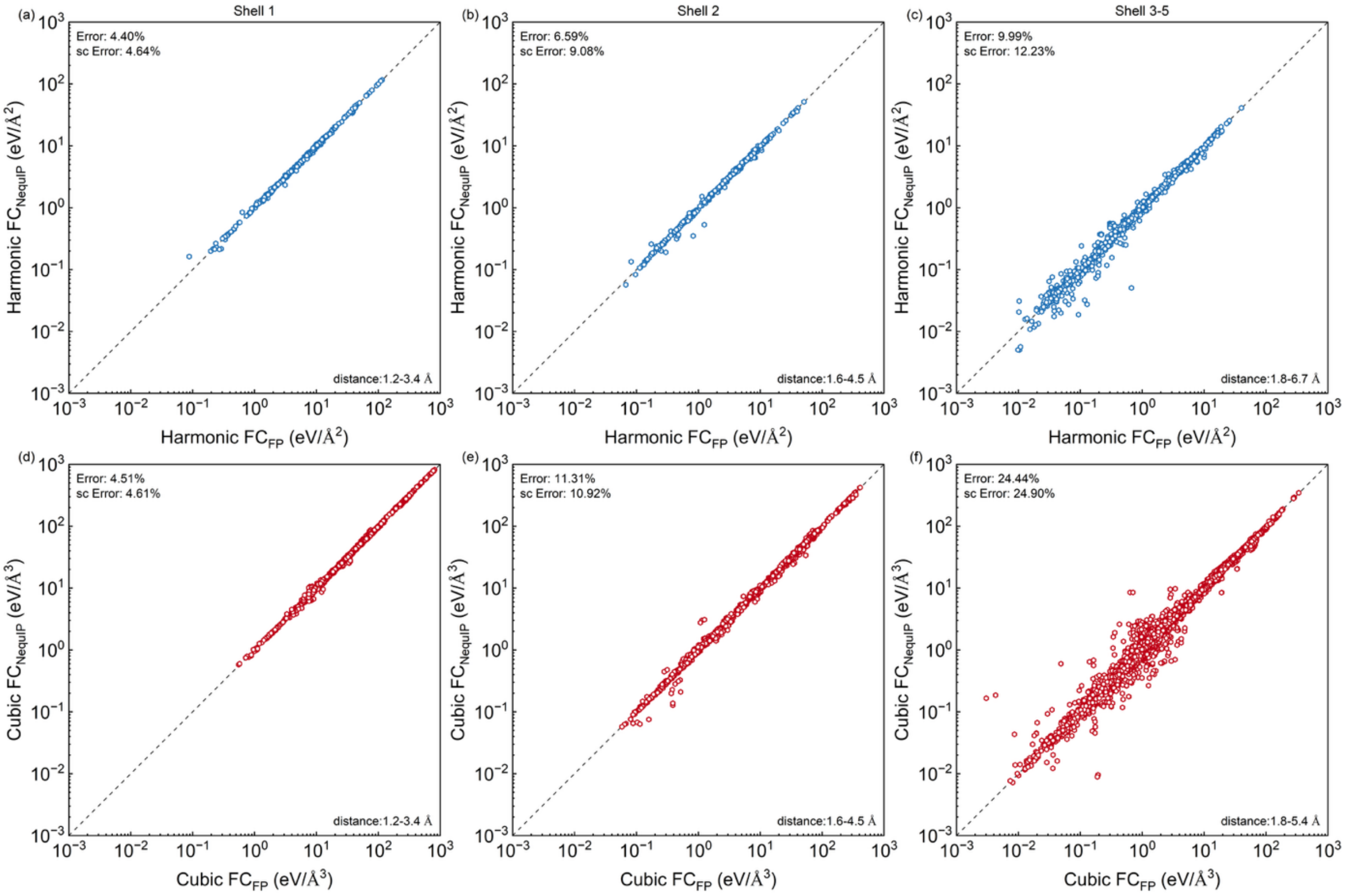

Figure 3. Force constants predicted by NequIP-OAM-XL versus DFT. (a–c) Second-order force constants and (d–f) third-order force constants in neighbour shell 1, shell 2 and shells 3–5, respectively. Each point represents the Frobenius norm of the force-constant tensor for an individual cluster. “Error” denotes the relative Frobenius norm error averaged over all 253 materials, and “sc” denotes the corresponding average over the 33 materials for which IFC2s were computed in a larger supercell. The interatomic distance $d$ (for IFC2) and the longest side $d_{max}$ of the atom triplet (for IFC3) are given as the 5th–95th percentile ranges across materials.

Note that the apparent error of the distant-shell IFC3 also depends on the force-constant extraction method. For the 72 materials whose IFC3 are fitted by the finite-displacement (FD) method, the mean error in shells 3–5 is 34.0%, compared with 20.6% for the 181 materials fitted using LASSO regression. Because LASSO shrinks weak, long-range interaction terms directly to zero, it suppresses the noisy, near-zero components in both the DFT and uMLIP force-constant tensors, thereby naturally yielding a lower relative error[46–48]. Regarding phonon transport properties, the accurate IFC2 ensures reliable group velocities, whereas phonon lifetimes that are governed jointly by the scattering phase space and the IFC3 suffering from the growing deviations in medium-range anharmonic interactions. Consequently, the errors observed for phonon scattering rates are significantly larger than those for group velocities. These results suggest that the limited accuracy of IFC3, particularly beyond the nearest-neighbour interactions, is likely the dominant bottleneck in further improving lattice thermal conductivity calculations with current universal MLIPs.

The 33 “sc” materials (requiring larger supercells) with large $\kappa_L$ deviations represent a class of materials close to dynamical instability. Among them, the 15 materials for which only one of the two methods (DFT or uMLIP) finds imaginary modes in the initial supercell have larger IFC2 errors than the materials computed entirely in the initial supercell. Specifically, the mean IFC2 errors are 14.8% versus 6.2% in the second shell and 17.8% versus 9.7% in shells 3–5, while their acoustic-branch frequency error is twice as large. For these materials, the IFC2 deviations of the uMLIP are large enough to alter the predicted dynamical stability. In contrast, the distant-shell IFC3 errors of the 33 “sc” materials are no larger than those of the remaining materials, as 24.9% versus 24.4% in shells 3–5, because these anharmonic interactions are already poorly captured by the uMLIP across the entire dataset. Near a dynamical instability, even comparable errors in the force constants are strongly amplified into large discrepancies in the soft-mode frequencies, scattering phase space, and phonon lifetimes.

## 2.3 Analysis of Specific Materials

To investigate the effect of force-constant errors on $\kappa_L$, we performed a mode-resolved analysis of three strongly anharmonic materials, BiLaPd[49], AuCs[50] and PbTe[51,52], as shown in Fig. 4. All three exhibit $\kappa_L$ below 3 $\mathrm{W \cdot m^{-1} \cdot K^{-1}}$ and crystallize in the half-Heusler, CsCl-type and rock-salt structures, respectively. The $\kappa_L$ values calculated with DFT are 2.93, 0.359 and 0.898 $\mathrm{W \cdot m^{-1} \cdot K^{-1}}$, and those of NequIP-OAM-XL are 3.76, 0.439 and 0.707 $\mathrm{W \cdot m^{-1} \cdot K^{-1}}$. Therefore, NequIP-OAM-XL overestimates $\kappa_L$ for BiLaPd and AuCs and underestimates it for PbTe. The corresponding results for the high-$\kappa_L$ materials diamond and Si are given in Fig. S4 of the Supporting Information.

NequIP-OAM-XL reproduces the phonon dispersions of the three materials well, as shown in Fig. 4a–c, the group velocities weighted by the modal $\kappa_L$ contributions differ from DFT by less than 5% (Fig. 4d–f). Because current uMLIPs do not provide Born effective charges, the non-analytical correction (NAC) cannot be applied. We therefore recomputed the DFT $\kappa_L$ without the NAC and found that it changes $\kappa_L$ by less than 5%. This confirms that the missing NAC is not the main source of the $\kappa_L$ discrepancy, and the DFT results without NAC are used as the reference below. Weighted by the modal contributions to $\kappa_L$, the three-phonon scattering phase space $P_3$ changes by at most +7.4% in PbTe, 0% in AuCs and -4.8% in BiLaPd, respectively (Fig. 4j–l). The number of available scattering channels thus remains essentially unchanged, indicating that the large discrepancies in scattering rates (Fig. 4g–i) originate primarily from the three-phonon coupling strength.

The scattering strength depends on both the IFC2 and the IFC3. The three-phonon matrix elements are obtained by projecting the IFC3 onto the phonon eigenvectors and scaling by the phonon frequencies, and both the eigenvectors and the frequencies are determined by the IFC2. To isolate the effect of the IFC3 error, we substituted the NequIP-OAM-XL IFC3 into the $\kappa_L$ calculations while keeping the IFC2 from DFT, ensuring that the resulting change in $\kappa_L$ arises from IFC3. Conversely, substituting only IFC2 isolates the effect of the harmonic error. We find that the IFC3 error alone changes $\kappa_L$ substantially in all five materials, by 14% in diamond, 8% in Si, and 14–20% in the three strongly anharmonic materials.

Specifically, in AuCs, IFC3 errors are the dominant source of discrepancy, which independently increasing $\kappa_L$ by 19%, whereas IFC2 errors contribute only 6%. In PbTe, the softened predicted IFC2 reduces the $\kappa_L$, whereas its weaker IFC3 conversely increases it by 20%. The two errors act in opposite directions, their partial cancellation results in a net underestimation of 22%, which is smaller than the 30% reduction caused by the IFC2 error alone. Finally, this demonstrates that even if the harmonic properties of the uMLIP were fully corrected, the remaining IFC3 error would still lead to $\kappa_L$ deviations in these strongly anharmonic materials.

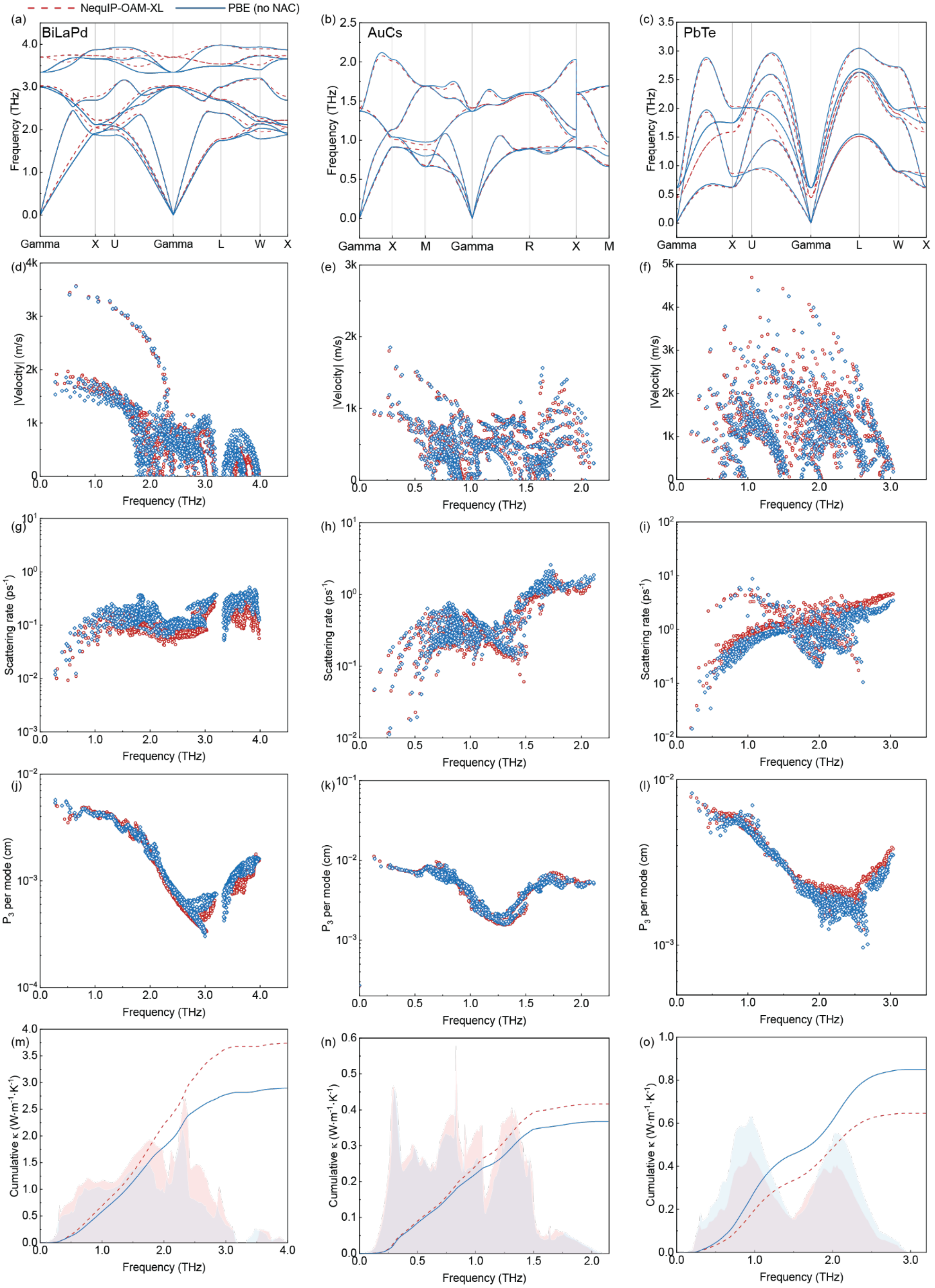

Figure 4. Mode-resolved comparison of DFT without NAC (blue solid line) and NequIP-OAM-XL (red dashed line) for BiLaPd, AuCs and PbTe (left to right) at 300 K. (a–c) Phonon dispersion. (d–f) Phonon group velocity. (g–i) Phonon scattering rate, including three-phonon and isotope scattering. (j–l) Three-phonon scattering phase space of each mode. (m–o) Cumulative $\kappa_L$ of the particle-like contribution, with the spectral $\kappa_L$ shaded in arbitrary units.

# 3. Discussion

Using DFT with the PBE functional as the reference, we have systematically assessed the reliability of uMLIPs for calculating the lattice thermal conductivity. For the 255 materials for which both methods yield valid $\kappa_L$ values, NequIP-OAM-XL shows no systematic bias relative to DFT results, with an SRME of 0.17 with no systematic overestimation or underestimation. MACE-MPA-0 shows considerably larger errors, with an SRME of 0.37 for its 239 materials, and systematically underestimates $\kappa_L$ of high-$\kappa_L$ materials. While the group velocities of NequIP-OAM-XL are almost perfectly closed with SRME of 0.05, the phonon lifetimes deviate considerably more as the SRME is 0.30. For MACE-MPA-0, the corresponding values are 0.09 and 0.50, therefore the lifetime error dominates for both models.

The largest discrepancies are closely related to dynamical stability. Of the 293 materials that are dynamically stable under DFT with PBE functional, NequIP-OAM-XL fails to calculate a valid $\kappa_L$ for 38 due to imaginary frequency modes. Among the remaining 255 materials, the 33 systems whose IFC2 had to be recomputed in a larger supercell exhibit an SRME of 0.43, compared with 0.13 for the other materials. These 33 materials lie near the threshold of dynamical instability, where force-constant errors of comparable magnitude are strongly amplified in the soft-mode frequencies, the scattering phase space and the phonon lifetimes. In large-scale thermal-conductivity screening with uMLIPs, materials close to instability should therefore be identified separately and verified with DFT necessarily, with large errors are also more frequent at low-$\kappa_L$. MACE-MPA-0 fails calculating $\kappa_L$ for 54 materials, 41 of them for the imaginary frequency.

A direct comparison of the NequIP-OAM-XL force constants reveals the origin of these errors. The nearest-neighbour IFC2 and IFC3 are both reproduced well, with mean errors of approximately 4.5%, but the IFC3 error grows much more rapidly with interatomic distance, reaching 24% in shells 3–5 compared with 10% for IFC2. Most of these interactions lie within the cutoff radius of the model and are in principle learnable. Our mode-resolved analysis of representative materials further demonstrates that even when the phonon dispersion and the scattering phase space are almost unchanged, the IFC3 error alone changes $\kappa_L$ by 14–20%. In PbTe, this anharmonic error acts in the opposite direction to the softened harmonic properties, such that error cancellation in the final $\kappa_L$ masks the underlying IFC3 deviation. Therefore, neither the overall accuracy of $\kappa_L$ nor a comparison of the overall force constants magnitude is sufficient to judge whether the anharmonicity is accurately captured by uMLIP. Since the third derivatives of the energy are not directly constrained when a model is trained only on energies and forces, future uMLIPs for thermal transport should treat the IFC3 as an independent training or validation target and include anharmonic displacement configurations in their training dataset.

Finally, several methodological factors warrant consideration. The force-constant and mode-resolved analyses were performed for NequIP-OAM-XL, whose harmonic properties agree closely with DFT, so that the effect of the anharmonic errors can be isolated. The $\kappa_L$ was computed within the relaxation-time approximation including only three-phonon and isotope scattering, without four-phonon scattering or the temperature renormalization of the phonon frequencies. These effects may change the magnitude of the errors in strongly anharmonic materials. The IFC3 extraction scheme also influences the results, as the choice of the regularization parameter in LASSO regression has a marked effect on the calculated $\kappa_L$ in such systems[48]. In addition, because current uMLIPs are mostly trained on DFT data, we used DFT with PBE functional as the reference to eliminate discrepancies arising from mismatched exchange–correlation functionals. When benchmarking uMLIP-based $\kappa_L$ against thermal-conductivity databases constructed with PBEsol (such as Phonix), the systematic difference in equilibrium volumes between the two functionals (Fig. S1) must also be considered. Overall, for high-$\kappa_L$ materials, uMLIPs such as NequIP-OAM-XL already offer an efficient alternative to first-principles calculations, whereas MACE-MPA-0 that trained without OMat24 still underestimates them systematically. It should also be noted that the training data of uMLIPs are typically generated with less stringent DFT settings than our reference calculations, such as a lower plane-wave cutoff, looser convergence criteria and PBE+U for some transition-metal compounds. Errors in the training data propagate to the uMLIPs[53], and they are therefore included in the deviations reported here, which measure the reliability of uMLIPs relative to well-converged DFT calculations. For strongly anharmonic systems and materials near dynamical instability, targeted fine-tuning or active learning remains essential to achieve reliable thermal transport calculations.

# 4. Methods

## 4.1 Auto-kappa-MLIP

Auto-kappa is an automated workflow for calculating anharmonic phonon properties based on first-principles methods. In this workflow, the Vienna Ab Initio Simulation Package (VASP)[54] is employed to perform structural relaxation and to compute total energies and Hellmann-Feynman forces. The k-point meshes of the DFT calculations were generated with a length parameter of 20 Å. For the DFT calculation, the non-analytical correction was applied with the mixed-space approach[55] using Born effective charges and dielectric tensors from density functional perturbation theory, whereas it was not applied for the uMLIPs. Subsequently, ALAMODE[20] is used to fit the displacement and force data to extract the harmonic and anharmonic IFCs, which are then utilized to evaluate phonon dispersions, phonon scattering rates, and the lattice thermal conductivity. The IFC2 and IFC3 were normally extracted from supercells containing at most 150 atoms. For the IFC2, this limit was increased to 200 atoms when imaginary modes were found in the initial supercell, and the IFC3 was fitted with LASSO to randomly displaced configurations when the number of displacement patterns was large.

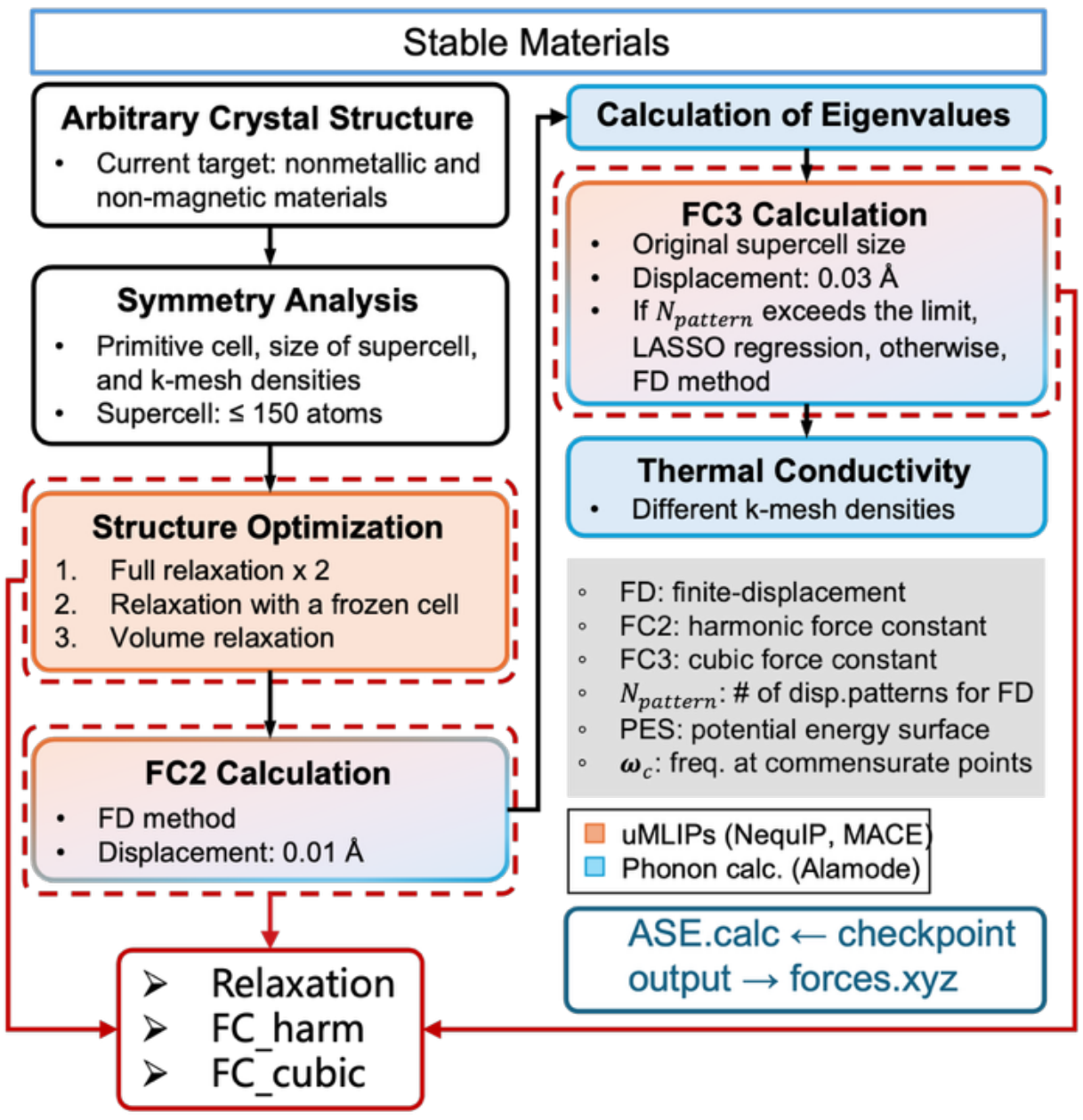

Figure 5. Workflow of auto-kappa-MLIP

Building on the auto-kappa framework, we incorporate MLIPs and develop an auto-kappa-MLIP workflow, as shown in Fig. 5. During the intricate workflow, the structure optimization as well as the evaluation of energies and atomic forces are performed using uMLIPs predictions in place of first-principles calculations, while the subsequent phonon-property calculations are still carried out with ALAMODE. The MLIPs are generally trained on a large dataset of DFT-calculated energies and forces, enabling them to predict the energies and forces of new configurations with high accuracy. By replacing the computationally expensive DFT calculations with uMLIPs predictions, we can significantly reduce the computational cost of the workflow while maintaining reasonable accuracy in the calculated thermal conductivity.

We further found that storing the predicted energies and forces in the extended XYZ format enables seamless reading by the Atomic Simulation Environment (ASE) package[56] and thus supports the downstream calculations. With MLIPs replacing force evaluations, the computational time per displaced configuration is reduced to below 0.03 second on NVIDIA GH200 Grace Hopper Superchip, substantially lowering the overall computational cost. In this work we use the NequIP-OAM-XL model[57,58], which is pre-trained on the OMat24 dataset[59] and fine-tuned on the sAlex[59] and MPtrj datasets[60], and the MACE-MPA-0 (medium) model[61], which is trained on the MPtrj and sAlex datasets.

All phonon transport properties are evaluated at 300 K. The lattice thermal conductivity $\kappa_L$ is the sum of the particle-like contribution and the coherent contribution between phonon branches.

## 4.2 Data selection

To assess the accuracy of uMLIP-based thermal conductivity calculations, we selected crystalline materials from the Phonix database with the Kennard-Stone algorithm[39], which samples the feature space of the database uniformly. Valid DFT $\kappa_L$ values were obtained for 293 materials, which form the reference dataset of this work. Their crystal systems and DFT $\kappa_L$ are summarized in Fig. 6a. The dataset covers six crystal systems, determined with spglib[62] using a symmetry tolerance of 0.1 Å, and $\kappa_L$ ranges from 0.11 to 1670 $\mathrm{W \cdot m^{-1} \cdot K^{-1}}$. To examine the representativeness of the dataset, we compared it with the full Phonix database using UMAP[63], as shown in Fig. 6b. Material descriptors were generated with the matminer library[64], including both composition- and structure-based features, and were then embedded into a two-dimensional space. The grey dots and shading represent the 7077 entries of the Phonix database, and the coloured circles mark the 293 materials of this work, coloured by their DFT $\kappa_L$. Within the UMAP space the Phonix entries form several separate clusters. The selected materials are distributed over most of these clusters, including the isolated outer regions, and span the full range from low to high $\kappa_L$. This distribution reflects the nature of the Kennard–Stone algorithm, which initializes from the boundary extremes and iteratively maximizes inter-sample distances to ensure comprehensive coverage of the feature space.

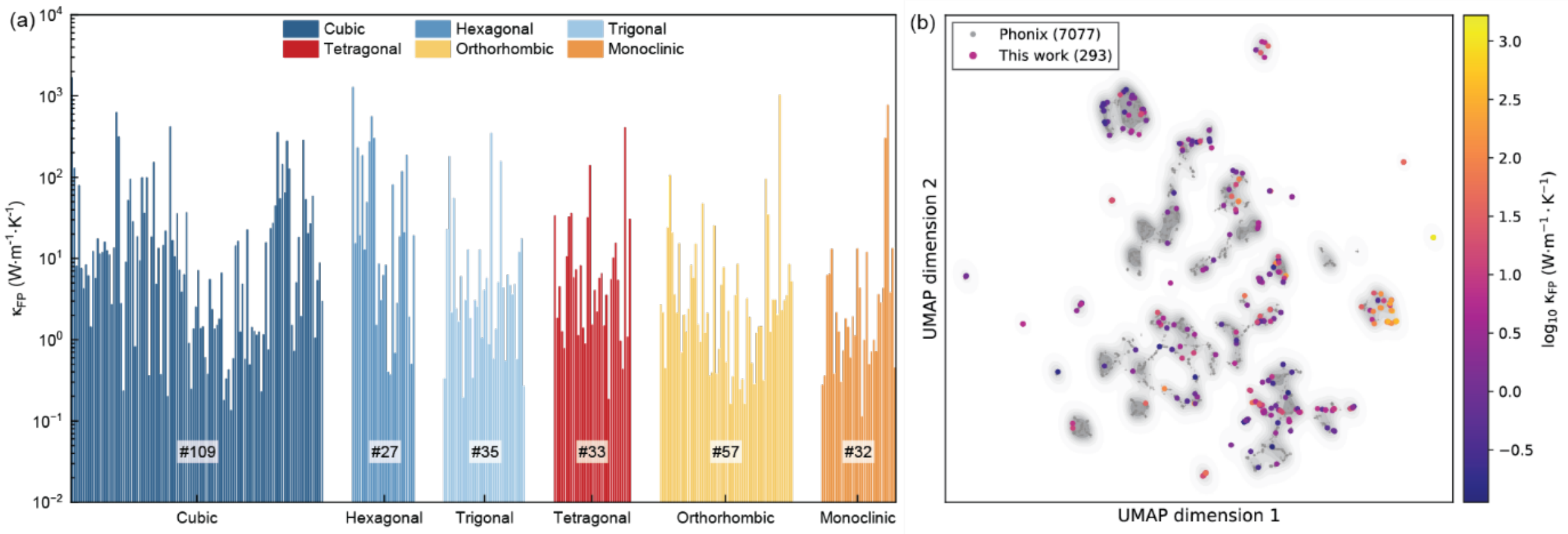

Figure 6. Dataset of this work, consisting of the 293 reference materials. (a) $\kappa_L$ of each material, grouped by crystal system. The numbers give the materials in each group. (b) UMAP projection of the matminer descriptors. Grey dots and shading show the Phonix database (7077 entries), and circles mark the 293 materials, coloured by $\log_{10}$ of the $\kappa_L$

## Acknowledgements

This work was partly supported by JST CREST Grant Number JPMJCR21O2, JST ARiSE Program Grant Number JPMJAR2627, JST SPRING Grant Number JPMJSP2108, and JSPS KAKENHI Grant Number JP22H04950 and JP24K07354. This research was partly supported by the National Research Foundation, Prime Minister’s Office, Singapore under its Campus for Research Excellence and Technological Enterprise (CREATE) programme. Numerical calculations were performed using the following supercomputers through the HPCI System Research Project (Project IDs: hp250202, hp260200): Grand Chariot at the Information Initiative Center, Hokkaido University; SQUID at the D3 Center, Osaka University; Wisteria/BDEC-01 at the Supercomputing Division, Information Technology Center, The University of Tokyo, and AOBA-B at the Cyberscience Center, Tohoku University. Additional resources were provided by the Miyabi at the Joint Center for Advanced High Performance Computing (JCAHPC), operated by the Information Technology Center, The University of Tokyo, and MASAMUNE-IMR at the Center for Computational Materials Science, Institute for Materials Research, Tohoku University. The computation was performed using Research Center for Computational Science, Okazaki, Japan (Project: 26-IMS-C171)

## Conflicts of interest

The authors declare no conflicts of interest.

## Data Availability Statement

The force constants, phonon properties by DFT with PBE functional supporting this article are available at Zenodo at 10.5281/zenodo.24919018. The auto-kappa-MLIP code is available at Zenodo at 10.5281/zenodo.25819413. The Phonix database for anharmonic phonon interactions is available at https://phonix-db.org.

## References

1. Yan, Q. & Kanatzidis, M. G. High-performance thermoelectrics and challenges for practical devices. *Nature Materials* **21**, 503–513 (2022).
2. Zuo, H. *et al.* High-uniformity liquid-cooling network designing approach for energy storage systems by graph-coupled genetic algorithm. *Journal of Energy Storage* **101**, 113866 (2024).

3. Wei, F. *et al.* Low frequency thermal stability of the TianQin inertial sensor. *International Communications in Heat and Mass Transfer* **164**, 108960 (2025).
4. Deng, C. *et al.* Numerical and experimental study of an integrated thermoelectric active cooling system for ultra-high temperature downhole electronics. *Applied Thermal Engineering* **271**, 126341 (2025).
5. Na, G. S. & Chang, H. A public database of thermoelectric materials and system-identified material representation for data-driven discovery. *npj Comput Mater* **8**, 214 (2022).
6. Gan, Y., Wang, G., Zhou, J. & Sun, Z. Prediction of thermoelectric performance for layered IV-V-VI semiconductors by high-throughput ab initio calculations and machine learning. *npj Comput Mater* **7**, 1–10 (2021).
7. Agne, M. T., Böger, T., Bernges, T. & Zeier, W. G. Importance of Thermal Transport for the Design of Solid-State Battery Materials. *PRX Energy* **1**, 031002 (2022).
8. Carrete, J., Li, W., Mingo, N., Wang, S. & Curtarolo, S. Finding Unprecedentedly Low-Thermal-Conductivity Half-Heusler Semiconductors via High-Throughput Materials Modeling. *Physical Review X* **4**, (2014).
9. Petretto, G. *et al.* High-throughput density-functional perturbation theory phonons for inorganic materials. *Scientific Data* **5**, (2018).
10. Ohnishi, M. *et al.* Database and deep-learning scalability of anharmonic phonon properties by automated brute-force first-principles calculations. *npj Comput Mater* **12**, 150 (2026).
11. Xie, T. & Grossman, J. C. Crystal Graph Convolutional Neural Networks for an Accurate and Interpretable Prediction of Material Properties. *Physical Review Letters* **120**, (2018).
12. Lee, J. & Asahi, R. Transfer learning for materials informatics using crystal graph convolutional neural network. *Computational Materials Science* **190**, 110314 (2021).
13. Wang, Z., Ma, J., Hu, R. & Luo, X. Predicting lattice thermal conductivity of semiconductors from atomic-information-enhanced CGCNN combined with transfer learning. *Appl. Phys. Lett.* **122**, 152106 (2023).
14. Wang, Z. *et al.* Fast and accurate prediction of lattice thermal conductivity via machine learning surrogates. *Digital Discovery* https://doi.org/10.1039/d6dd00278a (2026) doi:10.1039/d6dd00278a.
15. Zeni, C. *et al.* A generative model for inorganic materials design. *Nature* **639**, 624–632 (2025).
16. Merchant, A. *et al.* Scaling deep learning for materials discovery. *Nature* **624**, 80–85 (2023).
17. Lindsay, L., Broido, D. A. & Reinecke, T. L. First-Principles Determination of Ultrahigh Thermal Conductivity of Boron Arsenide: A Competitor for Diamond? *Physical Review Letters* **111**, (2013).
18. Broido, D. A., Malorny, M., Birner, G., Mingo, N. & Stewart, D. A. Intrinsic lattice thermal conductivity of semiconductors from first principles. *Applied Physics Letters* **91**, (2007).
19. Esfarjani, K., Chen, G. & Stokes, H. T. Heat transport in silicon from first-principles calculations. *Physical Review B* **84**, (2011).
20. Tadano, T., Gohda, Y. & Tsuneyuki, S. Anharmonic force constants extracted from first-principles molecular dynamics: applications to heat transfer simulations. *Journal of Physics: Condensed Matter* **26**, 225402 (2014).
21. Schelling, P. K., Phillpot, S. R. & Keblinski, P. Comparison of atomic-level simulation methods for computing thermal conductivity. *Phys. Rev. B* **65**, 144306 (2002).
22. Mingo, N. Anharmonic phonon flow through molecular-sized junctions. *Phys. Rev. B* **74**, 125402 (2006).
23. Shapeev, A. V. Moment Tensor Potentials: A Class of Systematically Improvable Interatomic Potentials. *Multiscale Modeling & Simulation* **14**, 1153–1173 (2016).

24. Behler, J. Constructing high-dimensional neural network potentials: A tutorial review. *International Journal of Quantum Chemistry* **115**, 1032–1050 (2015).
25. Bartók, A. P., Payne, M. C., Kondor, R. & Csányi, G. Gaussian Approximation Potentials: The Accuracy of Quantum Mechanics, without the Electrons. *Physical Review Letters* **104**, (2010).
26. Yang, X. *et al.* CURATOR: Building Robust Machine Learning Potentials for Atomistic Simulations Autonomously with Batch Active Learning. Preprint at https://doi.org/10.26434/chemrxiv-2024-p5t3l (2024).
27. Behler, J. & Parrinello, M. Generalized Neural-Network Representation of High-Dimensional Potential-Energy Surfaces. *Phys. Rev. Lett.* **98**, 146401 (2007).
28. Blank, T. B., Brown, S. D., Calhoun, A. W. & Doren, D. J. Neural network models of potential energy surfaces. *J. Chem. Phys.* **103**, 4129–4137 (1995).
29. Witkoskie, J. B. & Doren, D. J. Neural Network Models of Potential Energy Surfaces: Prototypical Examples. *J. Chem. Theory Comput.* **1**, 14–23 (2005).
30. Chen, C. & Ong, S. P. A universal graph deep learning interatomic potential for the periodic table. *Nature Computational Science* **2**, 718–728 (2022).
31. Fu, X. *et al.* Learning Smooth and Expressive Interatomic Potentials for Physical Property Prediction. in *Proceedings of the 42nd International Conference on Machine Learning* (eds Singh, A. et al.) vol. 267 17875–17893 (PMLR, 2025).
32. Batatia, I., Kovacs, D. P., Simm, G. N. C., Ortner, C. & Csanyi, G. MACE: Higher Order Equivariant Message Passing Neural Networks for Fast and Accurate Force Fields. in *Advances in Neural Information Processing Systems* (eds Oh, A. H., Agarwal, A., Belgrave, D. & Cho, K.) (2022).
33. Li, J. *et al.* Probing the Limit of Heat Transfer in Inorganic Crystals with Deep Learning. Preprint at https://doi.org/10.48550/arXiv.2503.11568 (2025).
34. Deng, B. *et al.* Systematic softening in universal machine learning interatomic potentials. *npj Comput Mater* **11**, 9 (2025).
35. Loew, A., Sun, D., Wang, H.-C., Botti, S. & Marques, M. A. L. Universal machine learning interatomic potentials are ready for phonons. *npj Comput Mater* **11**, 178 (2025).
36. Riebesell, J. *et al.* A framework to evaluate machine learning crystal stability predictions. *Nat Mach Intell* **7**, 836–847 (2025).
37. Póta, B., Ahlawat, P., Csányi, G. & Simoncelli, M. Thermal Conductivity Predictions with Foundation Atomistic Models. Preprint at https://doi.org/10.48550/arXiv.2408.00755 (2025).
38. Anam, M. Z. *et al.* A Comprehensive Assessment and Benchmark Study of Large Atomistic Foundation Models for Phonons. *Advanced Intelligent Discovery* **2**, e202500075 (2026).
39. Kennard, R. W. & Stone, L. A. Computer Aided Design of Experiments. *Technometrics* **11**, 137–148 (1969).
40. Vozár, L. & Hohenauer, W. Uncertainty of Thermal Diffusivity Measurements Using the Laser Flash Method. *Int J Thermophys* **26**, 1899–1915 (2005).
41. Cahill, D. G. Thermal conductivity measurement from 30 to 750 K: the $3\omega$ method. *Rev. Sci. Instrum.* **61**, 802–808 (1990).
42. Zhang, G.-X., Reilly, A. M., Tkatchenko, A. & Scheffler, M. Performance of various density-functional approximations for cohesive properties of 64 bulk solids. *New J. Phys.* **20**, 063020 (2018).
43. Haas, P., Tran, F. & Blaha, P. Calculation of the lattice constant of solids with semilocal functionals. *Phys. Rev. B* **79**, 085104 (2009).

44. Shao, X., Liu, P., Franchini, C., Xia, Y. & He, J. Assessing the performance of exchange-correlation functionals on lattice constants of binary solids at room temperature within the quasiharmonic approximation. *Phys. Rev. B* **108**, 024306 (2023).
45. He, L. *et al.* Accuracy of generalized gradient approximation functionals for density-functional perturbation theory calculations. *Phys. Rev. B* **89**, 064305 (2014).
46. Eriksson, F., Fransson, E. & Erhart, P. The Hiphive Package for the Extraction of High-Order Force Constants by Machine Learning. *Advanced Theory and Simulations* **2**, 1800184 (2019).
47. Zhou, F., Nielson, W., Xia, Y. & Ozoliņš, V. Lattice Anharmonicity and Thermal Conductivity from Compressive Sensing of First-Principles Calculations. *Phys. Rev. Lett.* **113**, 185501 (2014).
48. Fransson, E., Eriksson, F. & Erhart, P. Efficient construction of linear models in materials modeling and applications to force constant expansions. *npj Comput Mater* **6**, 135 (2020).
49. S s, B., Sankararajan, R., Manickam, S. & KlintonBrito, K. First-principles investigation of XC- functionals and spin–orbit coupling in the LaPdBi Heusler alloy for energy harvesting applications. *Solid State Communications* **409**, 116298 (2026).
50. Ono, S. Two-Dimensional Ionic Crystals: The Cases of IA-VII Alkali Halides and IA-IB CsAu. *J. Phys. Soc. Jpn.* **91**, 094606 (2022).
51. Lu, Y., Sun, T. & Zhang, D.-B. Lattice anharmonicity, phonon dispersion, and thermal conductivity of PbTe studied by the phonon quasiparticle approach. *Phys. Rev. B* **97**, 174304 (2018).
52. Delaire, O. *et al.* Giant anharmonic phonon scattering in PbTe. *Nature Mater* **10**, 614–619 (2011).
53. Kaplan, A. D. *et al.* A Foundational Potential Energy Surface Dataset for Materials. Preprint at https://doi.org/10.48550/arXiv.2503.04070 (2025).
54. Kresse, G. & Furthmüller, J. Efficient iterative schemes for ab initio total-energy calculations using a plane-wave basis set. *Physical Review B* **54**, 11169–11186 (1996).
55. Wang, Y. *et al.* A mixed-space approach to first-principles calculations of phonon frequencies for polar materials. *J. Phys.: Condens. Matter* **22**, 202201 (2010).
56. Hjorth Larsen, A. *et al.* The atomic simulation environment—a Python library for working with atoms. *Journal of Physics: Condensed Matter* **29**, 273002 (2017).
57. Tan, C. W. *et al.* High-performance training and inference for deep equivariant interatomic potentials. *Digital Discovery* **5**, 1558–1567 (2026).
58. Kavanagh, S. R. *et al.* Fast and Accurate Equivariant Foundation Models for Atomistic Simulation. Preprint at https://doi.org/10.48550/arXiv.2607.28461 (2026).
59. Barros-Luque, L. *et al.* The Open Materials 2024 (OMat24) inorganic materials dataset and models. *Nat Comput Sci* **6**, 642–652 (2026).
60. Deng, B. *et al.* CHGNet as a pretrained universal neural network potential for charge-informed atomistic modelling. *Nat Mach Intell* **5**, 1031–1041 (2023).
61. Batatia, I. *et al.* A foundation model for atomistic materials chemistry. *J. Chem. Phys.* **163**, 184110 (2025).
62. Togo, A., Shinohara, K. & Tanaka, I. Spglib: a software library for crystal symmetry search. *Science and Technology of Advanced Materials: Methods* **4**, 2384822 (2024).
63. McInnes, L., Healy, J. & Melville, J. UMAP: Uniform Manifold Approximation and Projection for Dimension Reduction. Preprint at https://doi.org/10.48550/arXiv.1802.03426 (2020).

64. Ward, L. *et al.* Matminer: An open source toolkit for materials data mining. *Computational Materials Science* **152**, 60–69 (2018).

# S.1 Comparison of relaxed volumes from PBE, PBEsol and uMLIPs

Figure S1 compares the equilibrium structures after full relaxation by DFT with PBE, PBEsol functionals and uMLIPs (NequIP-OAM-XL and MACE-MPA-0). The PBEsol structures are taken from the Phonix database, and the PBE, NequIP-OAM-XL and MACE-MPA-0 correspond to the relaxed configurations used in the force-constant calculations. The PBEsol volume is smaller than the PBE volume for every material by 5.3% on average, corresponding to a 1.3% shorter mean nearest-neighbour distance. This is consistent with the well-known tendency of PBE to overestimate the lattice constants of solids, which PBEsol was constructed to correct. The larger volume stretches the interatomic distances and flattens the local curvature of the potential-energy surface (PES), which softens the IFC2 and the phonon frequencies. When benchmarking uMLIP-based $\kappa_L$ against PBEsol-based thermal-conductivity databases, this functional discrepancy therefore constitutes a systematic source of error.

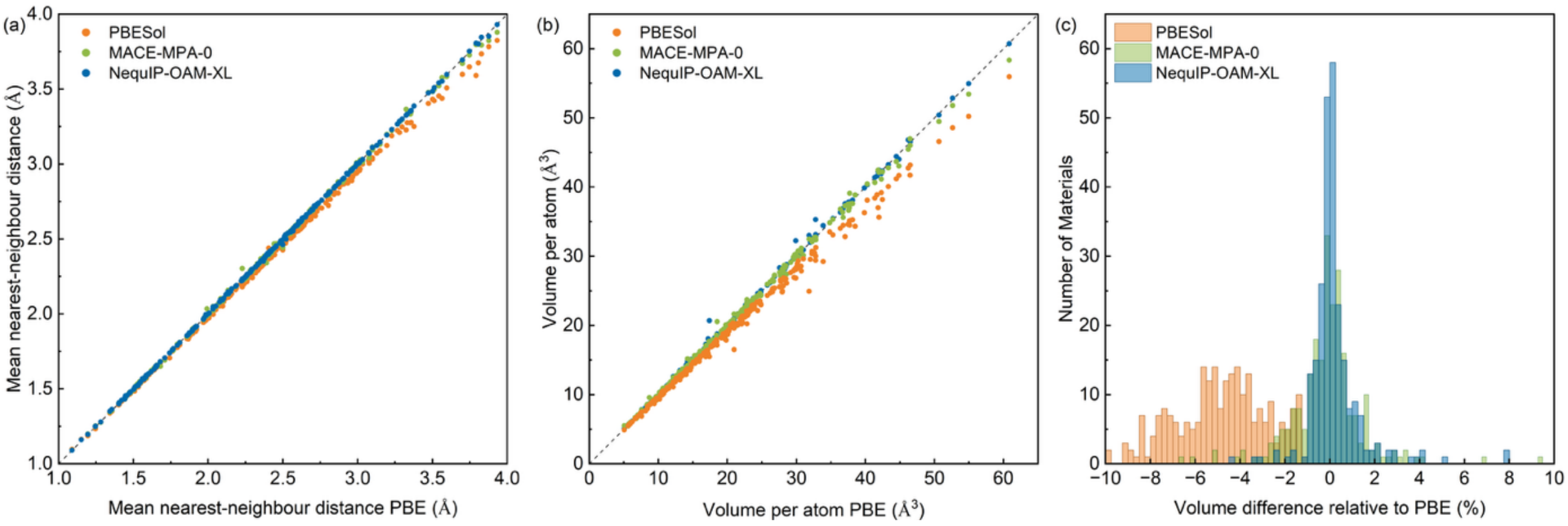

Figure S1. Comparison of the relaxed structures from DFT with PBE, PBEsol functionals and uMLIPs. (a) Mean nearest-neighbour distance and (b) volume per atom, with the PBE values on the horizontal axis. (c) Distribution of the volume deviation relative to PBE.

In contrast, NequIP-OAM-XL reproduces the PBE equilibrium volume closely, with a mean deviation of 0.3% increase and a mean absolute deviation of 0.7%, with volume expansion and contraction occurring in roughly equal proportions. The coupling between volume and phonon frequency follows the same trend as in the comparison of the functionals, as materials with a larger NequIP-OAM-XL volume also have lower acoustic and optical frequencies. The volume deviation, however, is not correlated with the errors in $\kappa_L$, group velocity or lifetime. Moreover, for the 160 materials whose volume deviation is below 0.5%, the mean softening of the optical branches is 1.25%, almost the same as the 1.35% found for all materials. Overall, the phonon softening of NequIP-OAM-XL thus originates from the curvature of the potential-energy surface itself rather than from the equilibrium volume, although for individual materials with large volume deviations the structural deviation dominates the $\kappa_L$ error. Finally, we note that most of the 11 outliers with a volume deviation exceeding 3% are layered or molecular crystals, such as InSe, $ScCl_3$, and Se, whose weak interlayer or intermolecular interactions are particularly sensitive to subtle details of the PES.

The equilibrium volumes of MACE-MPA-0 also show no systematic deviation. For its 239 materials, the mean deviation is −0.04% and the mean absolute deviation is 1.16%. The phonon softening of MACE-MPA-0 therefore also originates from the curvature of the PES itself rather than from the equilibrium volume. The volume deviation of MACE-MPA-0 is only weakly correlated with the $\kappa_L$ error and is not significantly correlated with the group-velocity and lifetime errors.

## S.2 Distance dependence of IFC2 and IFC3 errors.

To complement the shell-based analysis, we further examined how the IFC error varies with interatomic distance. The matched clusters were grouped by distance, and the relative error was calculated within each distance interval, as shown in Fig. S2. For IFC2, the mean relative error gradually increases from 4.4% at 1.5 Å to 36.7% at 6 Å and remains at about 40% at larger distances. The IFC3 error increases more rapidly with distance, from 6.0% at 1.5 Å to 90.1% at 4.5 Å. Notably, the rapid increase in the IFC3 error occurs well within the 6 Å cutoff radius of the model, which indicates that it cannot be attributed simply to an insufficient cutoff radius. These results show that NequIP-OAM-XL accurately describes the strong interactions between near neighbors, whereas its description of medium and long-range interactions, particularly the IFC3, still needs to be improved.

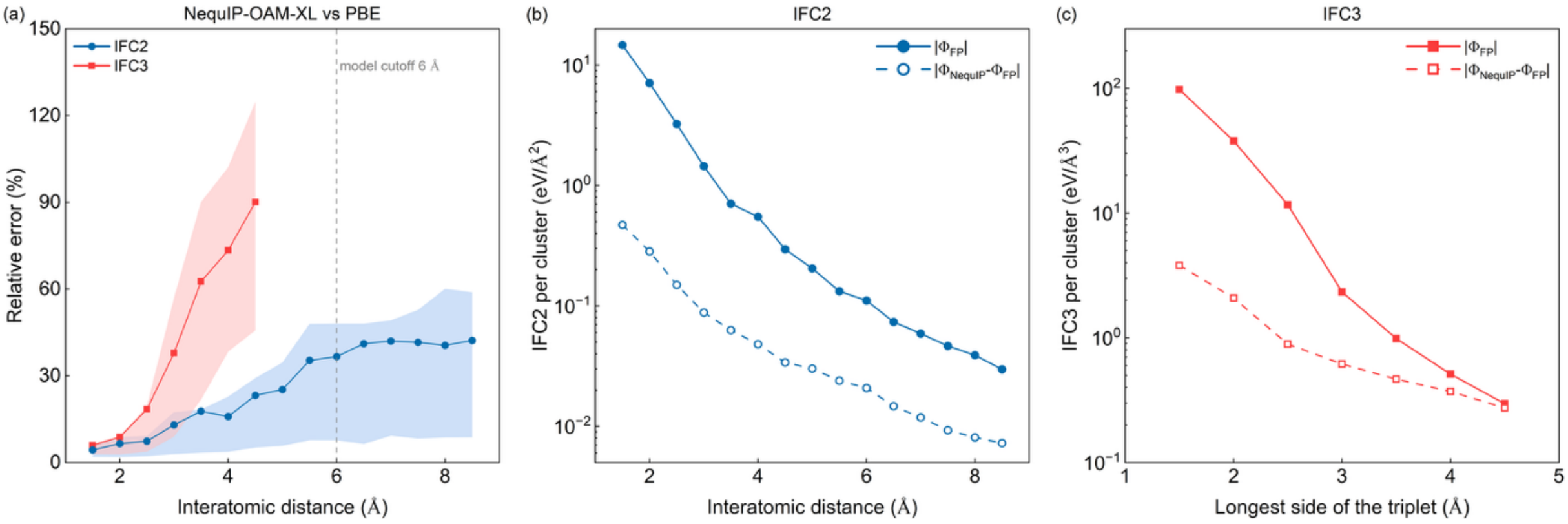

Figure S2. Dependence of the IFC error of NequIP-OAM-XL on interatomic distance. (a) Relative error of IFC2 and IFC3 with respect to DFT with PBE functional, averaged over materials. The shaded bands show the 25th to 75th percentiles, and the dashed line marks the 6 Å cutoff radius of the model. (b, c) Median magnitude over materials of the DFT IFCs and of the difference between NequIP-OAM-XL and DFT for IFC2 and IFC3.

## S.3 Force constants of NequIP-OAM-XL evaluated on the DFT structure.

We examine the protocol that using the uMLIP to directly compute forces on the DFT-optimized structure and the DFT displacement patterns and then fitting to force constants. To assess how this protocol affects the evaluation of the $\kappa_L$ error, we selected 14 materials and done the test. All calculating settings (supercell size, IFC3 cutoff and fitting methods, et al.) are identical to those of the DFT calculations with PBE functional, so that the only difference is the source of the forces. The 14 materials comprise the five materials of Sec. 2.3 and S.4.

The DFT structure usually is not the equilibrium structure of uMLIP, and the undisplaced structure therefore carries residual forces. For the seven materials in which all atoms occupy symmetry-fixed sites, the residual forces vanish by symmetry, and their largest component is below 0.002 meV/Å. For the other seven materials, which contain free internal coordinates, the largest component of the residual force is 16–246 meV/Å. In these seven materials the sum of the absolute IFC3 values thus increases by a factor of 1.2–5.0, whereas the phonon dispersion is nearly unchanged (within 0.04 $cm^{-1}$ of the result with the residual forces subtracted). In these seven materials, the error of the IFC3 relative to DFT value increases on average from 2.1% to 43% in the first shell, from 14.5% to 303% in the second shell and from 17% to 675% in shells 3–5, while the IFC2 is less changed. The scattering is therefore spuriously enhanced, and $\kappa_L$ is 1.5 to 100 times lower than DFT results, as shown in Fig. S3. In contrast, when subtracting the residual forces of the undisplaced structure from every displaced configuration, which is the standard procedure in auto-kappa, the $\kappa_L$ error returns to the level of the other materials on the DFT structure. Anam et al.[1] found that all uMLIPs in their study tend to overestimate the IFC3 but not the IFC2, with the largest deviations in the non-cubic structures, and listed the fitting procedure among the possible causes. Our test shows that the same signature appears when the residual forces on the DFT structure are not subtracted.

With the residual forces subtracted, the error obtained on the PBE structure is clearly smaller than that of the full workflow, as the SRME of the 14 materials is 0.18 on the DFT structure and 0.50 in the full workflow. The materials with all atoms on symmetry-fixed sites exhibit similar results but the materials with free internal coordinates strongly show the difference. For the materials with free internal coordinates, the errors of both the IFC2 and the IFC3 are larger in the full workflow than on the PBE structure in every shell, most strongly for the IFC3 in shells 3–5 (17.0% and 35.9%), whereas for the materials with all atoms on symmetry-fixed sites the two are almost the same. $ScCl_3$ is the most extreme case. The intralayer structure of NequIP-OAM-XL is almost identical to that of PBE (nearest-neighbour Sc–Cl distances of 2.509 Å and 2.510 Å), but the lattice is about 7.5% longer along the stacking direction, so that the shortest interlayer Cl–Cl distance increases from 4.23 Å to 4.67 Å, beyond the IFC3 cutoff of 4.3 Å, and the IFC3 no longer contains any interlayer anharmonic coupling. In the full workflow, several interlayer modes have lifetimes of the order of $10^5$ ps, which contributes most of $\kappa_P$, and $\kappa_L$ is 47 times higher than DFT result.

These results show that neither treatment of the forces on the DFT structure reflects the errors in the practical use of a uMLIP. In practice a uMLIP must relax the structure itself, and the main text therefore compares the full workflows.

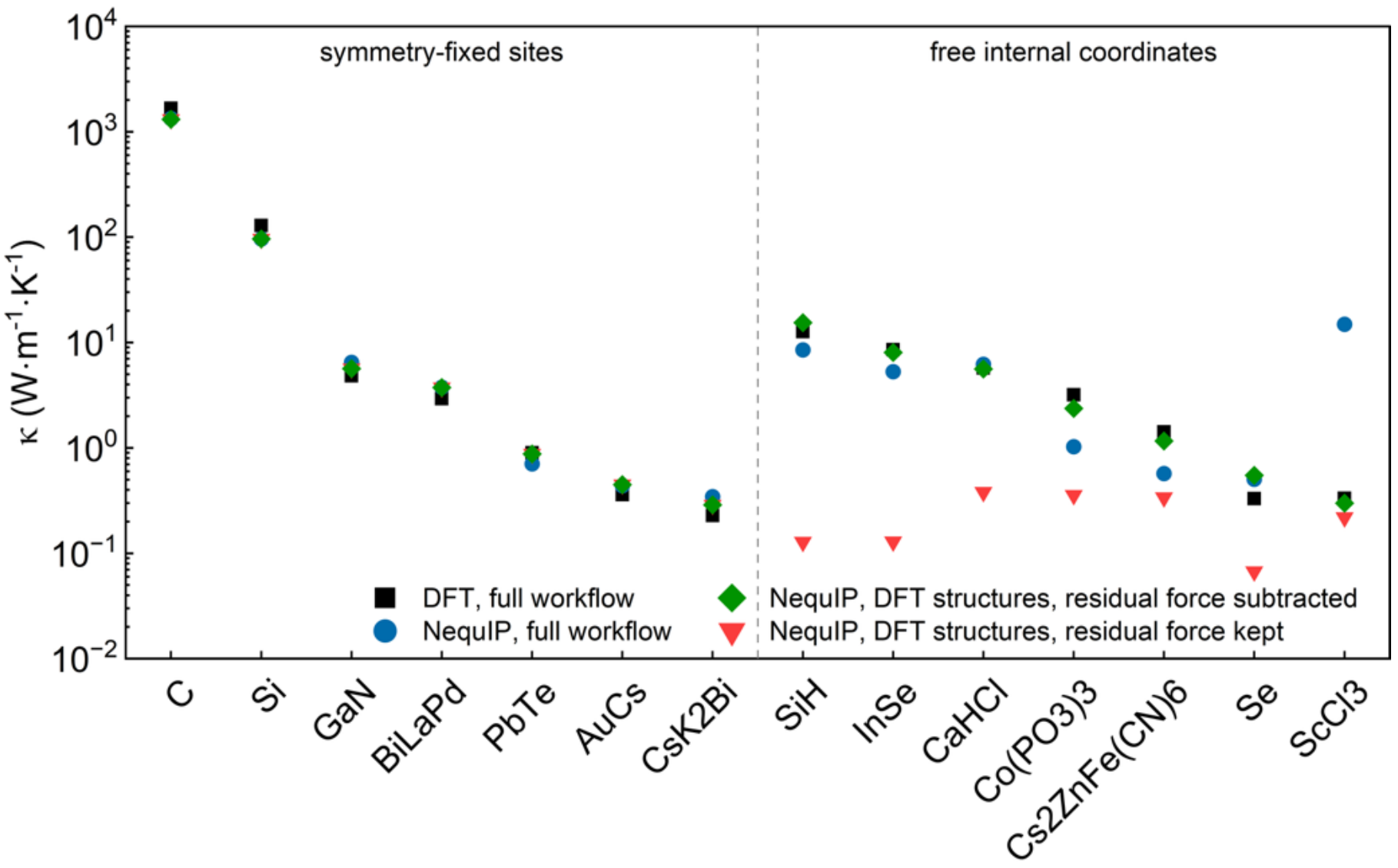

Figure S3. $\kappa_L$ of NequIP-OAM-XL computed on the DFT structures and DFT displacement patterns, compared with DFT and with the full NequIP-OAM-XL workflow. Materials to the left of the dashed line have all atoms on symmetry-fixed sites, and those to the right contain free internal coordinates. Within each group the materials are ordered by the DFT $\kappa_L$ results.

## S.4 Mode-resolved comparison for diamond and Si.

Figure S4 shows the mode-resolved comparison for diamond and Si, with the same quantities as in Fig. 4. The Born effective charges of both materials vanish, so the NAC has no effect on $\kappa_L$. The $\kappa_L$ of NequIP-OAM-XL is 1335 and 96.1 $\mathrm{W \cdot m^{-1} \cdot K^{-1}}$, which is 20% and 25% lower than the DFT values of 1669 and 129 $\mathrm{W \cdot}$ $m^{-1} \cdot K^{-1}$. The three-phonon scattering phase space weighted by the modal $\kappa_L$ contributions changes by only 3.4% and 4.5%. When only the IFC3 is replaced by that of NequIP-OAM-XL, $\kappa_L$ decreases by 14% in diamond and by 8% in Si, and the remaining deviation of Si originates from the harmonic properties.

## S.5 Isolating the effects of IFC2 and IFC3 errors on thermal conductivity.

To separate the effects of the IFC2 and the IFC3 in Section 2.3, the two were read from different files in ALAMODE and combined between DFT and NequIP-OAM-XL in the $\kappa_L$ calculations, with all other settings unchanged and without the NAC. In each cross-substituted calculation, the crystal structure (lattice parameters and atomic positions) was taken from the method providing IFC3. Control tests confirm that replacing only the crystal structure while retaining all DFT force constants alters $\kappa_L$ by at most 2.4%. The three-phonon scattering phase space was computed with ALAMODE on the same q-point mesh as $\kappa_L$. To compare the phase space of the modes that carry heat, $P_3$, λ of DFT and of NequIP-OAM-XL was averaged mode by mode with the same weights, namely the contributions of each mode to $\kappa_L$ in DFT without NAC.

## Reference

1. Anam, M. Z. *et al.* A Comprehensive Assessment and Benchmark Study of Large Atomistic Foundation Models for Phonons. *Advanced Intelligent Discovery* **2**, e202500075 (2026).

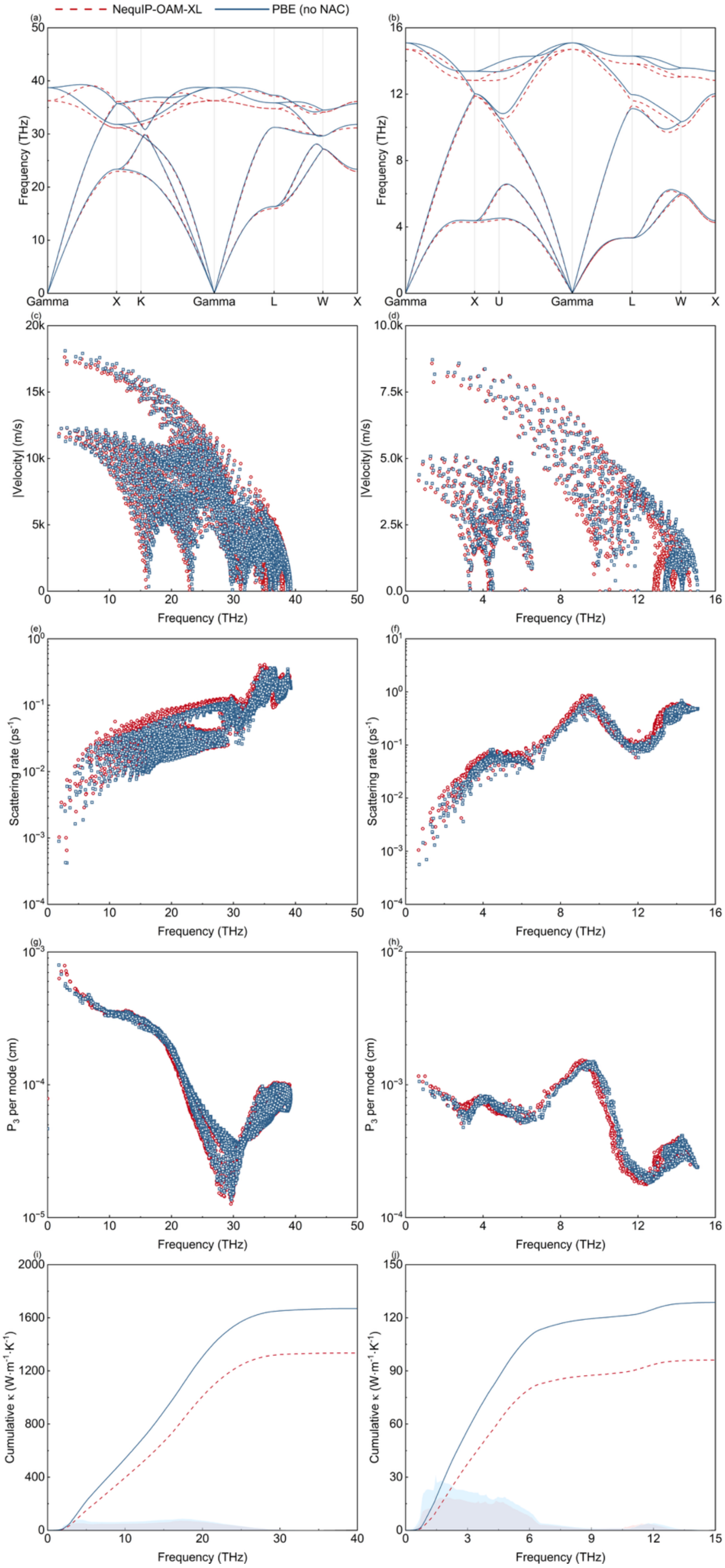

Figure S4. Mode-resolved comparison of DFT with PBE functional and NequIP-OAM-XL for diamond (left) and Si (right) at 300 K. The quantities shown are the same as in Fig. 4